\documentclass[10pt,conference,a4paper,twocolumn]{IEEEtran}
\IEEEoverridecommandlockouts
\usepackage{cite}
\usepackage{amsmath,amssymb,amsfonts}
\usepackage{algorithm}
\usepackage[noend]{algorithmic}
\usepackage{graphicx}
\usepackage{textcomp}
\usepackage[table]{xcolor}
\usepackage{soul}
\usepackage{changepage}
\usepackage{multirow}
\usepackage[acronym]{glossaries}
\usepackage{siunitx}
\usepackage{hyperref}
\usepackage[capitalize]{cleveref}
\usepackage{booktabs}
\usepackage{enumitem}
\usepackage[margin=10pt]{subcaption}
\usepackage{listings}
\usepackage[mode=buildnew]{standalone}
\usepackage{braket}
\usepackage{comment}
\usepackage{tikz}
\usepackage{quantikz}

\crefname{equation}{Eq.}{Eqs.}
\Crefname{equation}{Eq.}{Eqs.}
\crefname{subfigure}{Fig.}{Figs.}
\Crefname{subfigure}{Fig.}{Figs.}

\def\BibTeX{{\rm B\kern-.05em{\sc i\kern-.025em b}\kern-.08em
    T\kern-.1667em\lower.7ex\hbox{E}\kern-.125emX}}

\newcommand{\symqv}{\mbox{symQV}}
\sethlcolor{cyan}

\newacronym{qpe}{QPE}{Quantum Phase Estimation}
\newacronym{qft}{QFT}{Quantum Fourier Transformation}

\newacronym{iqft}{iQFT}{inverse QFT}

\newacronym{nisq}{NISQ}{noisy intermediate-scale quantum}
\newacronym{ftqc}{FTQC}{fault-tolerant quantum computing}
\newacronym{smt}{SMT}{Satisfiability Modulo Theories}

\definecolor{mygreen}{rgb}{0,0.6,0}
\definecolor{mygray}{rgb}{0.1,0.1,0.1}
\definecolor{mypurple}{rgb}{0.65,0.12,0.82}
\definecolor{myred}{rgb}{0.8,0.2,0.2} 
\definecolor{myviolet}{rgb}{0.75,0.1,0.85}

\lstdefinelanguage{OpenQASM}{
  keywords={OPENQASM, include, qreg, creg, gate, measure, U, cx, barrier, reset, if, int, uint, float, angle, bit, bool, let, box, extern, const, break, continue, return, cal, defcal, def, pragma, input, output, then, swap},
  keywordstyle=\color{black}, 
  ndkeywords={pi, tau, true, false, null}, 
  ndkeywordstyle=\color{mypurple}\bfseries,
  identifierstyle=\color{black},
  stringstyle=\color{myred}, 
  comment=[l]{//},
  commentstyle=\color{mygray}\itshape,
  morecomment=[s]{/*}{*/},
  classoffset=5, 
  keywords={assert, assert_E, assert_S, assert_C}, 
  keywordstyle=\color{myviolet}\bfseries,
  classoffset=0, 
  morestring=[b]", 
  morestring=[s]{'}{'}, 
}[keywords,comments,strings]

\begin{document}


\title{Efficient Symbolic Execution of Dynamic and Static Quantum Circuits in the Phase Domain}

\author{
    \IEEEauthorblockN{Karl Aaron Rudkowski$^1$ \hspace{1cm} Abhoy Kole$^1$ \hspace{1cm} Rolf Drechsler$^{1, 2}$}
    \IEEEauthorblockA{
        $^1$Cyber-Physical Systems, DFKI GmbH, 28359 Bremen, Germany \\
        $^2$Institute of Computer Science, University of Bremen, 28359 Bremen, Germany \\
        $\{$karlaaron, drechsler$\}$@uni-bremen.de, Abhoy.Kole@dfki.de
    }
}

\maketitle

\begin{abstract}
In recent years, quantum hardware and algorithms are continuously increasing in complexity, possibly involving hundreds of qubits, or even interweaving quantum and classic states in \textit{dynamic circuits}.
For modern quantum systems, relying on an intuitive understanding or exhaustive testing of the complete state space is not sufficient to ensure that the system's observed behavior is as desired.
Towards an efficient and complete verification, \textit{symbolic methods} are a promising approach, but their current application to quantum circuits, and especially dynamic ones, is limited.

We propose a framework for the symbolic execution of static and dynamic quantum circuits targeting the phase domain.
Our framework is based on symbolic representations of states in computational basis or phase domain, as well as transformations between these states.
With this, we can prove desired intermediate and final algorithm states, as well as equivalence between static or dynamic implementations.
Our experimental evaluations show that abstracting to the phase domain enables an efficient verification of static \gls{qft} circuits with up to 80 qubits, and static or dynamic inverse \gls{qft} circuits with up to 120 qubits.
Additionally, over 2000 mutants across multiple common fault types can be efficiently detected.
\end{abstract}


\section{Introduction}
Quantum computing has progressed from small proof-of-concept programs towards increasingly complex quantum software comprising larger circuits,
compiler transformations, and interactions between quantum and classical control~\cite{leite_ramalho_testing_2025}. Dynamic quantum circuits (DQCs)
further extend the conventional circuit model with mid-circuit measurements, qubit reset, and classical feed-forward, allowing measurement outcomes
obtained during execution to determine subsequent quantum operations~\cite{11299583}. While these capabilities enable more flexible and resource-efficient implementations, they also introduce additional dependencies between quantum and classical program states that must be considered when establishing program correctness. As quantum programs undergo increasingly sophisticated compilation and optimization, ensuring that the resulting transformations preserve the intended behavior becomes an important software-engineering concern.

Empirical studies of quantum software have demonstrated that quantum-specific bugs occur in practice and frequently arise in components concerned with
quantum operations, representations, compilation, and optimization~\cite{10.1145/3527330,aoun2022bugcharacteristicsquantumsoftware}. Moreover, identifying the root cause of quantum-specific failures can require substantial developer effort, while systematic debugging strategies remain limited~\cite{quetschlich_experience-based_2025}. At the same time, conventional debugging techniques cannot be transferred directly to quantum programs: intermediate quantum states cannot generally be inspected without affecting the computation, while their complete classical representation grows exponentially with the number of qubits~\cite{Rosa2026}. Consequently, manually inspecting circuit behavior or exhaustively evaluating concrete input states becomes increasingly impractical as quantum programs grow in size and complexity.

Assertions and formal verification provide mechanisms for reasoning about program correctness beyond individual executions. Existing quantum assertion
techniques can detect deviations from expected program states, but typically rely on measurements or additional quantum operations during 
execution~\cite{10.1145/3307650.3322213,li_projection-based_2020, rovara2025framework}. Symbolic execution offers a complementary direction by representing inputs and program states symbolically, thereby reasoning about multiple concrete executions simultaneously. Existing approaches have demonstrated symbolic verification of quantum programs~\cite{symqv}, symbolic execution of Hadamard--Toffoli circuits~\cite{10.1145/3571786.3573018}, and specialized symbolic execution for quantum error-correction programs~\cite{symex-qec}. However, general quantum-state representations can incur substantial computational costs as the number of qubits increases. Exploiting structure in a restricted symbolic domain therefore provides an opportunity for more efficient reasoning when the considered computation admits such a representation.

In this work, we exploit this opportunity and present a symbolic execution framework for static and dynamic quantum circuits in the phase domain. Instead of maintaining the complete quantum state vector, the framework symbolically tracks computational-basis values and phase expressions for individual qubits, together with symbolic classical states and path conditions. We define symbolic transition semantics for unitary operations as well as dynamic operations including measurement, reset, and classical feed-forward. Furthermore, assertions over intermediate and final symbolic states enable deviations from expected behavior to be detected and localized without requiring exhaustive enumeration of concrete inputs.

The main contributions of this work are:
\begin{itemize}
    \item A lightweight symbolic representation combining computational-basis, phase-domain, and classical states.

    \item Symbolic execution semantics for static and dynamic quantum circuits, including measurement, reset, and classical feed-forward.

    \item An assertion-based verification mechanism for checking intermediate and final symbolic states and localizing faults.

    \item An evaluation on \gls{qft} and \gls{iqft} circuits demonstrating fault detection, scalability, and performance compared with existing symbolic
    verification.
\end{itemize}

The remainder of this paper is organized as follows. Section~II introduces the quantum circuit model and symbolic execution, and discusses related work. Section~III presents the proposed symbolic execution framework, including the symbolic state representation, execution semantics, and assertion mechanism. Section~IV evaluates the framework in terms of fault detection and localization, scalability, and comparison with existing symbolic verification. Finally, Section~V concludes the paper and outlines directions for future work. 

\section{Background}

\begin{figure}[t!]
    \centering
    \begin{subfigure}{0.42\linewidth}
        \centering
        \includegraphics[width=0.9\linewidth]{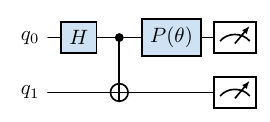}
        \caption{Static circuit}
        \label{fig:static}
    \end{subfigure}
    \begin{subfigure}{0.49\linewidth}
        \centering
        \includegraphics[width=0.9\linewidth]{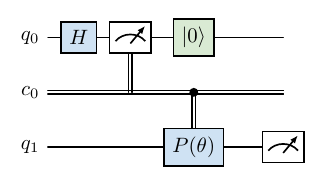}
        \caption{Dynamic circuit}
        \label{fig:dynamic}
    \end{subfigure}
    \caption{Static and dynamic quantum circuit models. Dynamic circuits
support mid-circuit measurement, classical feed-forward, and reset,
allowing measurement outcomes to affect subsequent quantum operations.}
\label{fig:circuit-model}

\end{figure}
\subsection{Quantum Circuit Model}

A quantum computation is commonly represented as a sequence of quantum operations acting on a set of qubits. A single qubit is described by the state
\begin{equation}
    \ket{\psi} = \alpha \ket{0} + \beta \ket{1},
\end{equation}
where $\alpha,\beta\in\mathbb{C}$ and $|\alpha|^2+|\beta|^2=1$. Quantum operations transform these states through unitary gates. In this work, we primarily consider the Hadamard gate $H$, Pauli-$X$ gate, controlled-$X$ gate, phase gate $P(\theta)$, and controlled-phase gate $CP(\theta)$.

Fig.~\ref{fig:circuit-model} illustrates the distinction between static and dynamic quantum circuits. A static quantum circuit consists of a predetermined sequence of quantum operations, typically followed by measurement, as illustrated in Fig.~\ref{fig:static}. In contrast, a dynamic quantum circuit allows measurement outcomes obtained during execution to influence subsequent operations (see Fig.~\ref{fig:dynamic}). In particular, dynamic circuits may contain
mid-circuit measurements, classically controlled quantum operations, and reset operations. A measurement of a qubit $q$ produces a classical outcome $m\in\{0,1\}$, which may subsequently control a quantum operation. For example,
\begin{equation}
    \mathbf{if}\; m=1\;\mathbf{then}\;P(\theta)\; q
\end{equation}
applies the phase rotation only when the measurement outcome is one. A reset operation restores a qubit to $\ket{0}$, allowing it to
participate in subsequent computation.


\subsection{Symbolic Execution}

Symbolic execution~\cite{10.1145/360248.360252} is a program-analysis technique that executes a program over symbolic values rather than concrete inputs. Instead of considering
individual input instances, program inputs are represented by symbolic variables, and program operations propagate symbolic expressions that capture the behavior of multiple concrete executions simultaneously. A symbolic execution state can generally be represented as
\begin{equation}
    \mathcal{S} = \langle \widetilde{s}, PC \rangle,
\end{equation}
where $\widetilde{s}$ denotes the symbolic program state and $PC$ is the path condition describing the constraints under which the current
execution path is feasible.

When a conditional operation depends on a symbolic value, execution may proceed along multiple feasible paths. For a symbolic condition $c$, the
corresponding paths are constrained by
\begin{equation}
    PC \land c
    \qquad\text{and}\qquad
    PC \land \neg c.
\end{equation}
Constraint solvers can subsequently determine the feasibility of the resulting symbolic conditions, enabling multiple concrete executions to
be reasoned about symbolically.

The same principle can be extended to quantum programs by symbolically representing quantum states and the effects of quantum operations~\cite{symqv,symex-qec}. In contrast to classical programs, however, symbolic execution of quantum circuits must account for quantum-state evolution and measurement outcomes. Dynamic quantum circuits introduce further interaction between quantum and classical states, as intermediate measurement outcomes may influence subsequent quantum operations.

\subsection{Related Work}\label{sec:rw}

Symbolic techniques have increasingly been explored for the analysis and verification of quantum programs. Carette et al.~\cite{10.1145/3571786.3573018} developed a symbolic evaluator for Hadamard--Toffoli circuits based on algebraic normal forms of Boolean expressions, providing an efficient representation for this restricted circuit class. Bauer-Marquart et al. introduced symQV~\cite{symqv}, a symbolic verification framework that represents quantum programs symbolically and reduces the verification of first-order specifications to SMT solving. More recently, Fang and Ying~\cite{symex-qec} developed a symbolic-execution framework that incorporates symbolic variables into quantum states and measurement outcomes, with a specialization based on symbolic stabilizer states for the analysis of quantum error-correction programs. These works demonstrate the potential of symbolic representations to avoid explicit reasoning over individual concrete executions. Our work follows this direction but develops a phase-domain symbolic representation and execution semantics for both static and dynamic quantum circuits.

Formal verification techniques have also been developed for other aspects of quantum programs. Hong et al.~\cite{10.1145/3508352.3549479}
proposed equivalence checking for dynamic quantum circuits, representing their functionality using ensembles of linear operators and employing
decision diagrams to check equivalence. Giallar~\cite{10.1145/3519939.3523431}, in contrast, targets the correctness of quantum compiler transformations. It uses a symbolic representation of quantum circuits together with rewrite rules to automatically verify that Qiskit compiler passes preserve circuit semantics. While these approaches address circuit equivalence and compiler correctness, respectively, our focus is symbolic execution of quantum programs and verification of properties at intermediate program points, including circuits containing measurement, reset, and classical feed-forward.

Assertions provide another complementary mechanism for detecting errors during quantum-program execution. Huang and Martonosi~\cite{10.1145/3307650.3322213} introduced statistical assertions that use repeated observations to check properties of classical, superposition, and entangled quantum states. Proq~\cite{li_projection-based_2020} expresses runtime assertions as projections and evaluates them through projective measurements, providing a principled mechanism for testing and debugging quantum programs. More recently, Rovara et al.~\cite{rovara2025framework} proposed a framework that translates different runtime assertions into measurement sets and reduces their execution overhead on quantum hardware. In contrast to these measurement-based runtime approaches, our framework evaluates assertions over symbolic program states. This enables properties of intermediate quantum and classical states to be checked during symbolic execution without requiring repeated circuit executions or direct observation of the corresponding quantum states.
\section{Symbolic Execution Framework}\label{sec:main}
We propose a symbolic execution framework for quantum circuits that focuses on state representations in the phase domain. 
Our framework consists of (1) symbolic representations of the execution state, (2) operations that define the state transitions, and (3) assertion semantics for property checking.

\subsection{Symbolic Execution State Representation}
Symbolic execution is described by transitions 
\mbox{$C_i \rightarrow C_{j}$}
between execution states.
Each state is represented as
$$
C =
\langle
\widetilde{\sigma},
\widetilde{Q},
PC
\rangle,
$$
where
$\widetilde{\sigma}$ is the symbolic classical state,
$\widetilde{Q}$ is the symbolic quantum state, and
$PC$ is the current path condition.

In the symbolic classical state $\widetilde{\sigma}$, each bit can be assigned a concrete value $\in\{0,1\}$, or a symbolic variable $b$ that represents both possible concrete values.
In the symbolic quantum state $\widetilde{Q}$, each qubit can be either in the computational basis, or in the phase domain.
In the computational basis, the qubit can take a concrete value $\in\{\ket{0},\ket{1}\}$, or a symbolic variable $\ket{x}$ that represents both possible concrete values.
In the phase domain, the qubit is represented by
$$ 
\ket{+_{\phi}} =
\frac{\ket{0} + e^{2\pi i\phi}\ket{1}}{\sqrt{2}},
$$
where $\phi$ is a concrete or symbolic expression.
Only the expression $\phi$ is actually propagated during the symbolic execution, because the remainder of the term is unchanged for all qubits in the phase domain.
Since physical phase is periodic with period $2\pi$, normalized phases are interpreted modulo 1:
\mbox{$
\phi \equiv \phi + k \pmod 1,\ k \in \mathbb{Z}
$.}

The phase domain avoids constructing a full $2^n$-dimensional symbolic state whenever the computation can be represented directly through symbolic phase expressions. 
Note that the computational basis and the phase domain are distinct:
$\ket{0}$ and $\ket{1}$ cannot express $\ket{+_{\phi}}$, but $\ket{+_{\phi}}$ also cannot be used to express $\ket{0}$ or $\ket{1}$.

\subsection{State Transitions}
The transitions 
\mbox{$C_i \rightarrow C_{j}$}
between the symbolic execution states are primarily defined over the sets of unitary quantum gates 
\mbox{$U=\{H,X,CX\}$} 
and 
\mbox{$U(\theta)=\{P(\theta),CP(\theta)\}$.}
In addition to these unitary semantics, the dynamic semantics $\{\operatorname{if}, \operatorname{measure}, \operatorname{reset}\}$ are supported.
Each transition modifies either $\widetilde{Q}$ or $\widetilde{\sigma}$.

\begin{table}
    \centering
    \caption{State Transitions. $\ket{}$ denotes value in computational basis (e.g. $\ket{x}$), all others  are in phase domain (e.g. $\phi$).}\label{tab:trans}
    \resizebox{\linewidth}{!}{
        \begin{tabular}{l l l l}
            \toprule
            \textbf{Gate} & \textbf{Input} & \textbf{Output} \\
            \midrule
            \multirow{2}{*}{$X(q)$} & $\widetilde{Q}(q)= \ket{x}$ & $\widetilde{Q}' = \widetilde{Q}[q \mapsto \ket{1-x}]$\\
            & $\widetilde{Q}(q) = \phi$ & $\widetilde{Q}' = \widetilde{Q}[q \mapsto -\phi]$ \\
            \midrule
            $CX(c,t)$ with & $\widetilde{Q}(t)= \ket{x_t}$ & $\widetilde{Q}' = \widetilde{Q}[t \mapsto \ket{x_t + x_c - (2x_tx_c)}]$ \\
            $\widetilde{Q}(c)= \ket{x_c}$ & $\widetilde{Q}(t) = \phi$ & $ \widetilde{Q}' = \widetilde{Q}[t \mapsto ((1 - 2*x_c)*\phi)]$ \\
            \midrule
            \multirow{2}{*}{$H(q)$} & $\widetilde{Q}(q) = \ket{x}$ & $\widetilde{Q}' = \widetilde{Q}[q \mapsto x/2]$ \\
            & $\widetilde{Q}(q) = x/2$ & $ \widetilde{Q}' = \widetilde{Q}[q \mapsto \ket{x}]$ \\
            \midrule
            $P(\theta,q)$ & $\widetilde{Q}(q) = \phi$ & $\widetilde{Q}' = \widetilde{Q}[q \mapsto (\phi + \frac{\theta}{2\pi})]$ \\
            \midrule
            $CP(\theta,c,t)$ with & $\widetilde{Q}(t) = \phi$ & $\widetilde{Q}' = \widetilde{Q}[t \mapsto (\phi + x_c\frac{\theta}{2\pi})]$ \\
            $\widetilde{Q}(c) = \ket{x_c}$ & & \\
            \midrule
            $\operatorname{if}\ (m=1)\ P(\theta,q)$ & $\widetilde{Q}(q) = \phi$ & $\widetilde{Q}' = \widetilde{Q}[q \mapsto (\phi'= \phi + m\frac{\theta}{2\pi})]$ \\
            $\operatorname{if}\ (m=0)\ P(\theta,q)$ & $\widetilde{Q}(q) = \phi$ & $\widetilde{Q}' = \widetilde{Q}[q \mapsto (\phi'= \phi + (1-m)\frac{\theta}{2\pi})]$ \\
            \midrule
            $m := \operatorname{measure}(q)$ & $\widetilde{Q}(q) = \ket{x}$ & $\widetilde{\sigma}' =
\widetilde{\sigma}[m \mapsto x]$ \\
            \midrule
            $\operatorname{reset(q)}$ & - & $\widetilde{Q}' =
\widetilde{Q}[q \mapsto \ket{0}]$ \\
            \bottomrule
        \end{tabular}
    }
\end{table}
\Cref{tab:trans} illustrates the defined state transitions by listing the gate, and its output depending on the input domain (computational basis or phase).
Most operations modify the quantum state $\widetilde{Q}$, and map input to output in the same domain (i.e. phase to phase and computational basis to computational basis).
The $H$ gate allows for transitions between the two domains.
Measurements modify the classical state $\widetilde{\sigma}$ instead of $\widetilde{Q}$ to write the measured computational basis state $\ket{x}$ as a classical value $b$.
For the $U(\theta)$ gates, inputs in the computational basis are not mapped because the gate would only change the phase associated with that basis execution, which has no influence on the symbolic computational basis value.

All of these operations transition strictly from one state to one state.
Separate execution branches are not required under this abstraction.
For the measurement, the result $b$ can be expressed as a symbolic variable that expresses both possible values.
For the classically conditioned gate, the specialized rule for the $P$ gate absorbs the classical condition directly.

\subsection{Assertion-Based Symbolic Execution}\label{sec:main:assert}
With the execution states and state transitions described above, the observed behaviour of quantum circuits is represented by symbolic expressions.
For these expressions, an \gls{smt} solver can be used to check if the circuit satisfies properties that the user defines in \textit{assertions}.
Assertions may be placed at intermediate stages to detect where the symbolic execution first deviates from the expected behaviour, or at the end of the circuit to check the final state.
Intermediate assertions have the benefit that errors may be caught more efficiently, since they do not have to propagate through the entire circuit first.
Properties can be defined for the entire circuit, only one qubit / bit, or any number of circuit components, because the quantum state $\widetilde{Q}$ and the classical state $\widetilde{\sigma}$ map each qubit / bit to one expression.

Desired properties could be the equivalence to a hardcoded expression, or to an expression that was generated by symbolically executing another circuit.
To check if the observed and desired expression are equivalent, they have to be in the same domain, as the two domains are distinct.
In the computational basis, the equivalence between the observed expression $\ket{x}$ and the desired expression $\ket{X}$ is expressed as 
\mbox{$
\ket{x} \equiv \ket{X}
$},
while equivalence between $\phi$ and $\Phi$ in the phase domain is defined modulo 1:
\mbox{$
\phi \equiv \Phi \pmod 1
$.}

To check if an assertion $A(cond)$ holds, we first try to find a counterexample by handing $cex := PC \wedge \neg(cond)$ to the \gls{smt} solver.
If $cex$ is unsatisfiable, the solver could not find a counterexample.
Consequently, $cond$ holds in all cases, regardless of the values assigned to the symbolic variables.

However, if $cex$ is satisfiable, the solver found an assignment to the symbolic variables such that $cond = false$, and the assertion fails.
Nonetheless, an assignment such that $cond = true$ might still be possible.
For example, for $\phi=x_0/2+x_1/4$  and $\Phi=x_0/2$, the assertion fails for $x_1=1$, and succeeds for $x_1=0$.
Therefore, we next try $ex := PC \wedge cond$.
If $ex$ is unsatisfiable, no variable assignment fulfills $cond=true$, and the assertion always fails.
In such a case, the circuit cannot be explored further, and the symbolic execution terminates.
The final state $C_{-1}$ represents the state before the assertion, without any changes.

However, if $ex$ is satisfiable, both assertion failure and success are possible, and two states $C_t, C_f$ follow.
In each of these two states, the path condition PC is extended by the relevant symbolic variable assignments $a_i$ identified by the solver for the corresponding query:
\begin{align*}
PC_t &= PC \wedge (\bigwedge a_i \operatorname{for} a_i \in \operatorname{solver}(ex)) \\
PC_f &= PC \wedge (\bigwedge a_i \operatorname{for} a_i \in \operatorname{solver}(cex))
\end{align*}
Only symbolic variables that change the outcome are relevant.
In the example above, the two states would be $PC_t = PC \wedge x_1=0$ and $PC_f = PC \wedge x_1=1$, while assignments to $x_0$ do not change the equivalence $\phi \equiv \Phi$.
The state $C_f$ with path condition $PC_f$ represents the assertion failure, and does not continue symbolic execution.
The state $C_t$ with path condition $PC_t$ represents the assertion success, and continues the symbolic execution.
Since both the assertion failure and the condition for the assertion outcome are represented in the states, $C_t$ can use the desired expression in its quantum state $\widetilde{Q}$:
\mbox{
$
\widetilde{Q}' = \widetilde{Q}[q \mapsto \Phi]
$
}.

\section{Evaluation}
We consider three research questions:
\begin{enumerate}[leftmargin=1.2cm]
    \item[\textbf{RQ1}] Which fault types can our approach identify?
    \item[\textbf{RQ2}] How does our approach scale for a rising number of qubits?
    \item[\textbf{RQ3}] How does our approach compare to other symbolic execution frameworks?
\end{enumerate}

Our evaluation is based on three \gls{qft}~\cite{qft} implementations: (1) static \gls{qft}, (2) static \gls{iqft}, and (3) dynamic \gls{iqft}.
\begin{figure}[h]
    \raggedright
    \begin{subfigure}{\linewidth}
         \raggedright
        \includegraphics[width=\linewidth]{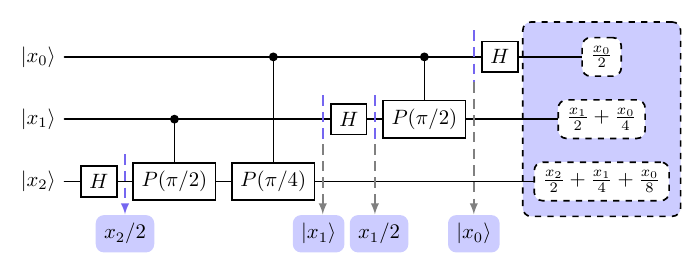}
        \caption{Static \gls{qft}}
        \label{fig:qft:qft}
    \end{subfigure}
    \begin{subfigure}{\linewidth}
         \raggedright
        \includegraphics[width=\linewidth]{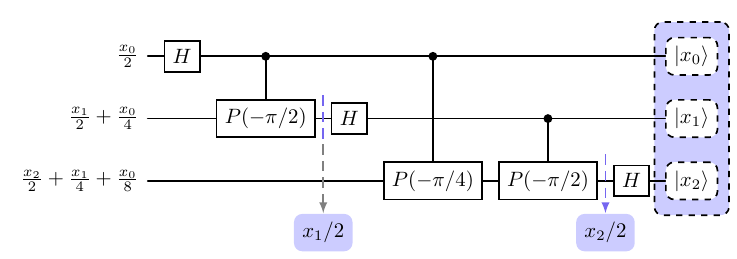}
        \caption{Static \gls{iqft}}
        \label{fig:qft:iqfts}
    \end{subfigure}
    \begin{subfigure}{\linewidth}
         \raggedright
        \includegraphics[width=\linewidth]{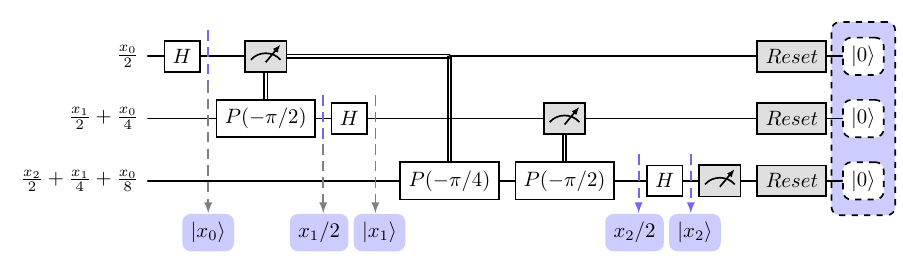}
        \caption{Dynamic \gls{iqft}}
        \label{fig:qft:iqftd}
    \end{subfigure}
    \hfill
    \caption{3-qubit \gls{qft} example, annotated with expected states}
    \label{fig:qft}
\end{figure}

\Cref{fig:qft} illustrates a 3-qubit example circuit for each.
The circuits consist of $H$ gates, and $P(\theta)$ gates that are controlled either by a qubit (in static circuits), or a classical bit (in dynamic circuits).
Dynamic circuits feature a measure and reset of each qubit to enable reuse of qubits.

In the diagrams, the blue boxes annotate the states that are expected throughout the execution, and therefore asserted.
For \gls{qft}, the qubits are initialized to symbolic variables $\ket{x_{n-1}\dots x_0}$ in the computational basis, and the circuit should output the phases $\ket{+_{\phi_j}}$~\cite{qft}:
\begin{align*}
    \ket{+_{\phi_j}} &= \frac{\ket{0} + e^{2\pi i\phi_j}\ket{1}}{\sqrt{2}}\\
    \text{with } \phi_j &= (0.x_{n-1-j} x_{n-j} \dots x_{n-1})_2 \\
\end{align*}
For example, with the input $\ket{110}$, \gls{qft} should calculate $\ket{+_{\phi_j}},j\in\{0,1,2\}$ with
\begin{align*}
    \phi_0 &= 0.1_2 &&= \frac{1}{2} \\
    \phi_1 &= 0.11_2 &&= \frac{1}{2}+\frac{1}{4} \\
    \phi_2 &= 0.011_2 &&= \frac{0}{2}+\frac{1}{4}+\frac{1}{8} \\
\end{align*}
For \gls{iqft}, these phases depending on symbolic variables $x_i$ are the assumed input, and the circuit should calculate the variables $\ket{x_i}$ in the computational basis.
For dynamic \gls{iqft}, the expected phases are only an intermediate result, as the final state after reset should be $\ket{0\dots0}$.
In addition to these, other intermediate states are also asserted throughout.
Specifically, the domain transition by the $H$ gate is of interest.
If a bug causes a qubit value to be outside the expected domain, the final result of the circuit will also be wrong, and a complete symbolic execution of the circuit is not necessary to detect it.

All experiments are conducted on an AMD Ryzen 7 PRO 5850U with 48GB RAM, using the Z3 \gls{smt} solver~\cite{z3}.

\begin{figure*}
    \raggedright
    \begin{subfigure}{0.32\textwidth}
         \raggedright
        \includestandalone[width=\linewidth]{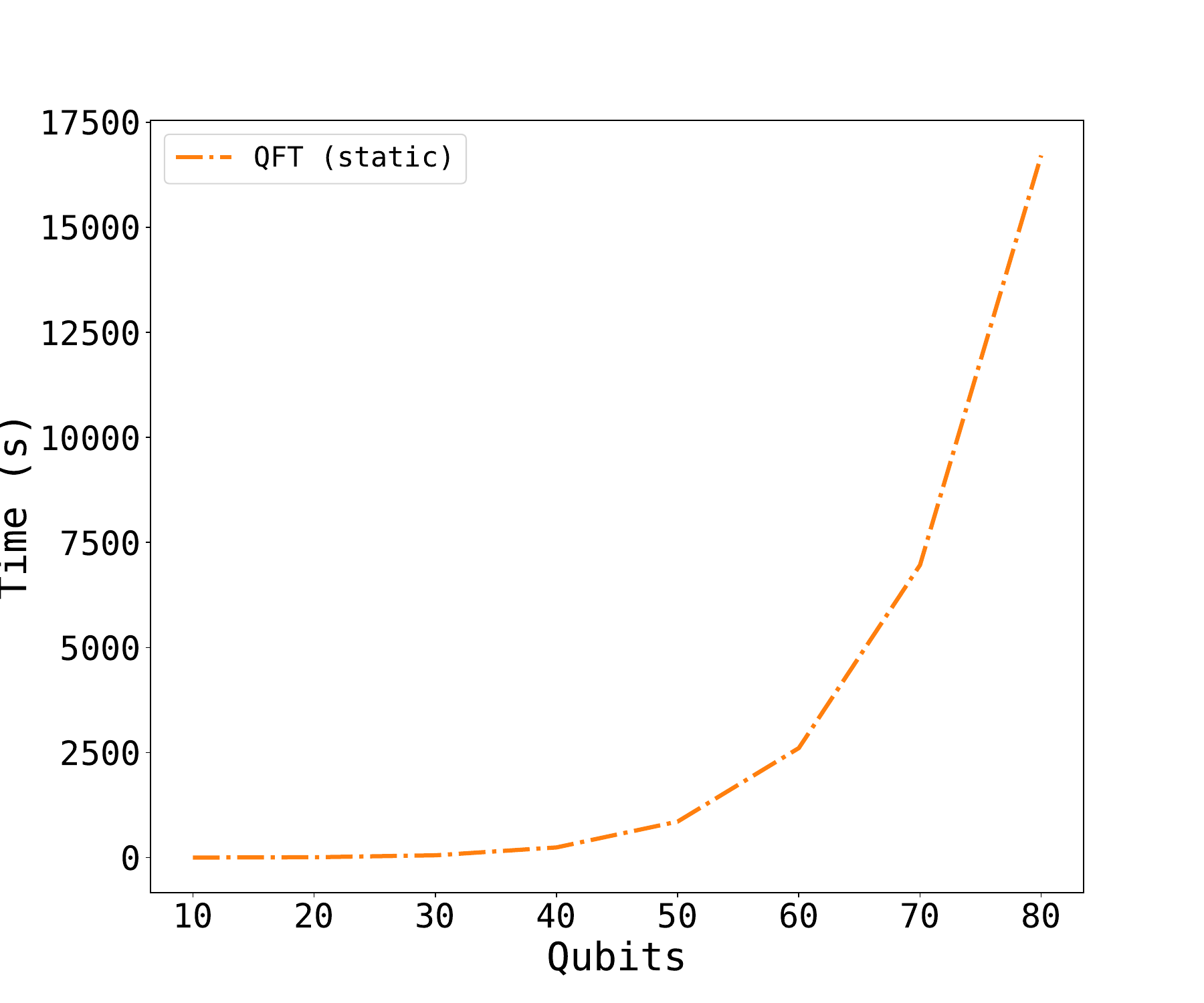}
        \caption{Our framework: \gls{qft}}
        \label{fig:eval:qft}
    \end{subfigure}
    \begin{subfigure}{0.32\textwidth}
         \raggedright
        \includestandalone[width=\linewidth]{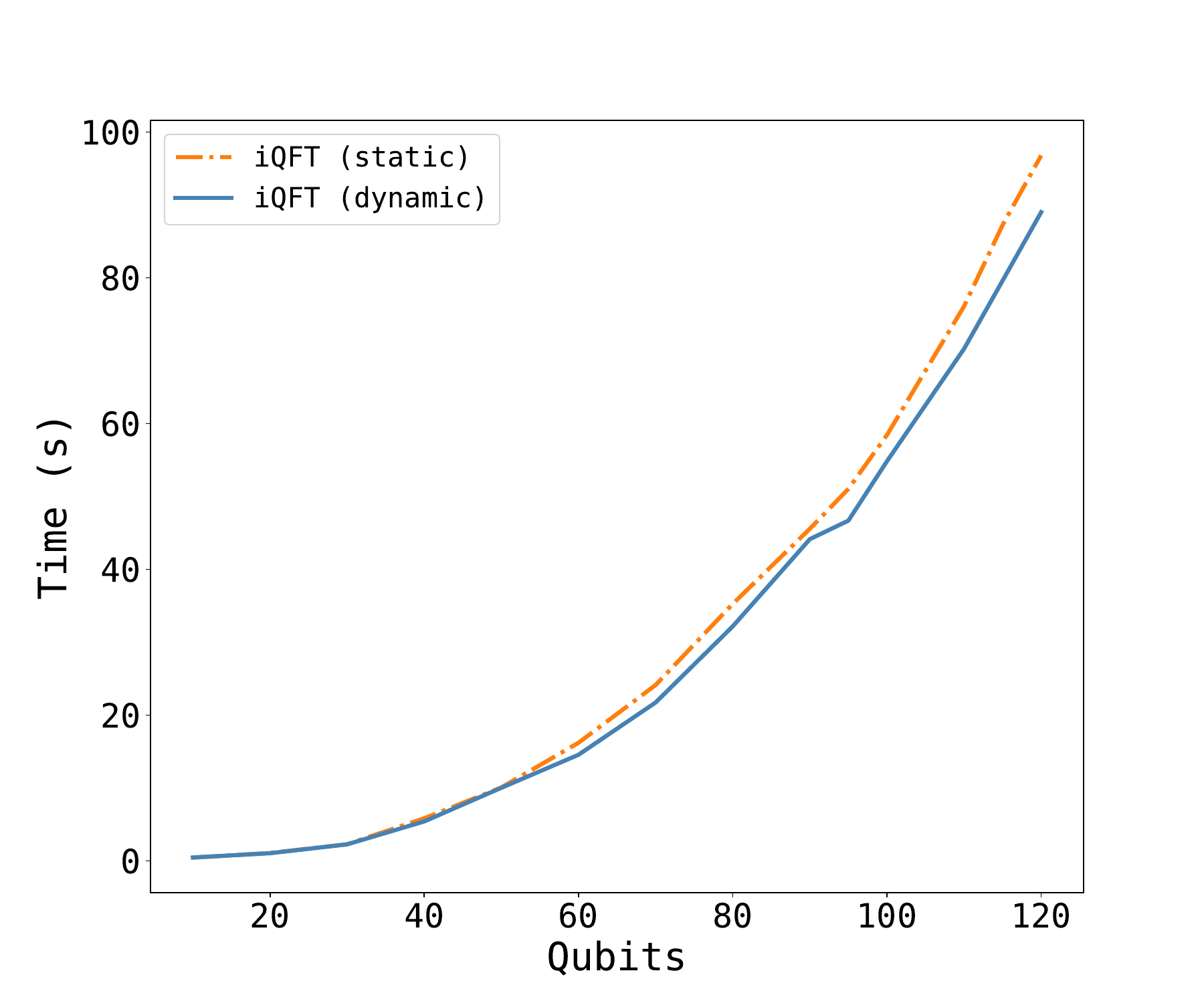}
        \caption{Our framework: \gls{iqft}}
        \label{fig:eval:iqft}
    \end{subfigure}
    \begin{subfigure}{0.32\textwidth}
         \raggedright
        \includestandalone[width=\linewidth]{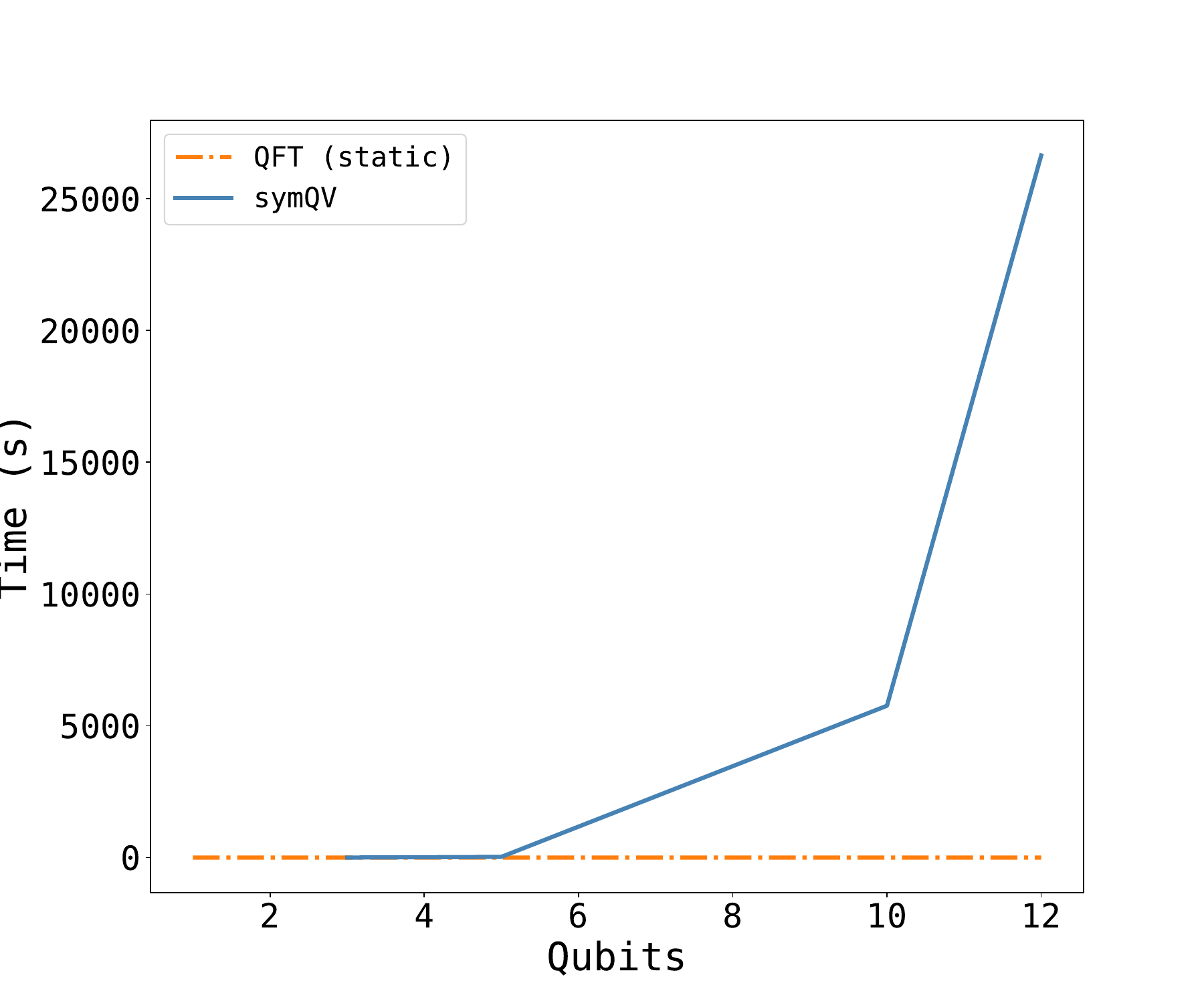}
        \caption{Comparison to \symqv{}~\cite{symqv} for \gls{qft}}
        \label{fig:eval:comp}
    \end{subfigure}
    \hfill
    \caption{Runtime comparisons for \gls{qft} and static / dynamic \gls{iqft} circuits in different scenarios}
    \label{fig:eval:all}
\end{figure*}
\subsection{Scalability}
Modern quantum algorithms can be very complex, involving hundreds of gates and qubits.
With rising complexity, the expressions generated by our framework can become more complex, which means longer \gls{smt} solver times.
While we can minimize the extent of this development, for example by using intermediate assertions with smaller conditions that express only parts of the desired circuit state, some sort of run time increase is inevitable.
In the following, we consider the three \gls{qft} implementations with a rising number of qubits (and therefore rising number of gates), and measure the run time for each.

\Cref{fig:eval:qft} and \cref{fig:eval:iqft} illustrate the run time development for \gls{qft} and \gls{iqft} circuits, respectively.
Between these two, the run time differs strongly:
our framework takes over \qty{4.5}{\hour} to process a \gls{qft} circuit with 80 qubits, while \gls{iqft} circuits with up to 120 qubits can be verified in less than \qty{2}{\minute}.
\gls{qft} circuits take longer because their expected final state consists of complex expressions, as seen in \cref{fig:qft:qft}.
For each new qubit $n+1$, one additional final expression that includes all $n+1$ symbolic variables $x_i$ has to be evaluated.
In contrast, for \gls{iqft}, each new qubit only results in an additional final expression with at most one symbolic variable $x_i$.
The intermediate assertions have similar expressions in all three cases, and each takes less than \qty{1}{\second}.
Of the \gls{iqft} circuits, both static and dynamic versions yield similar run times.

\subsection{Fault Detection}
In the development of quantum circuits, different types of errors can occur.
We consider two of the most common types of faults~\cite{Rosa2026}, wrong gate usage (using the wrong gate, leaving out a gate, or using the wrong control qubit / bit), and wrong matrix computation (wrong $\theta$ for $U(\theta)$ gates).
For each of these fault types, we generated one mutant per possible fault location in 16 qubit \gls{qft}, and 32 qubit \gls{iqft} circuits.

\begin{table}
    \centering
    \caption{Fault localization for 16 qubit \gls{qft}, 32 qubit \gls{iqft}}\label{tab:faults}
    \resizebox{\linewidth}{!}{
        \begin{tabular}{c l r r r r}
            \toprule
            \multirow{2}{*}{\textbf{Circuit}} & \multirow{2}{*}{\textbf{Fault Type}} & \multirow{2}{*}{\textbf{\# Mutants}} & \multirow{2}{*}{\textbf{Average Time (\unit{\second})}} & \multicolumn{2}{c}{\textbf{Assertions}}  \\ 
            \cmidrule(lr){5-6}
            & & & & Intermediate & Final \\
            \midrule
            \multirow{4}{*}{\rotatebox[origin=c]{90}{\gls{qft}}} & remove gate $\in\{H,CP\}$ & 136
             & 2.12 & 11.03\% & 88.97\% \\
            & replace gate ($CP(\theta)\rightarrow P,H\rightarrow X$) & 136
             & 2.14 & 11.03\% & 88.07\% \\
            & wrong control ($q[i]\rightarrow q[i-1]$) & 105
             & 2.42 & 0\% & 100.00\% \\
            & wrong phase ($CP(\theta=\pi),CP(-\theta)$) & 240
             & 2.40 & 0\% & 100.00\% \\
             \midrule
            \multirow{4}{*}{\rotatebox[origin=c]{90}{\parbox{12mm}{\centering Static\\\gls{iqft}}}} & remove gate $\in\{H,CP\}$ & 528
             & 3.33 & 93.94\% & 6.06\% \\
            & replace gate ($CP(\theta)\rightarrow P,H\rightarrow X$) & 528
             & 3.37 & 93.94\% & 6.06\% \\
            & wrong control ($q[i]\rightarrow q[i-1]$) & 465
             & 3.46 & 100.00\% & 0\% \\
            & wrong phase ($CP(\theta=\pi),CP(-\theta)$) & 992
             & 3.46 & 100.00\% & 0\% \\
             \midrule
            \multirow{4}{*}{\rotatebox[origin=c]{90}{\parbox{12mm}{\centering Dynamic\\\gls{iqft}}}} & remove gate $\in\{H,P,\operatorname{measure},\operatorname{reset}\}$ & 591
             & \qty{3.73}{\second} & 94.59\% & 5.41\% \\
            & replace gate ($H\rightarrow X$) & 32
             & \qty{1.76}{\second} & 100.00\% & 0\% \\
            & wrong control ($c[i]\rightarrow c[i\pm1]$) & 992
             & \qty{3.83}{\second} & 100.00\% & 0\% \\
            & wrong phase ($P(\theta=\pi),P(-\theta)$) & 992
             & \qty{3.82}{\second} & 100.00\% & 0\% \\
            \bottomrule
        \end{tabular}
    }
\end{table}
\Cref{tab:faults} shows the results of our fault evaluation.
It lists the number of mutants for each circuit and fault type, the average time it took to identify each mutants, and how the assertion failures are broken down by intermediate and final assertion.
In general, the mutants were found in under \qty{4}{\second}.
Between the four fault types, no major run time differences were observed.
Between the three circuit types, our framework performs better for the \gls{iqft} circuits, as discussed above.
As an additional observation, for the 32-qubit \gls{qft}, verifying a single mutant would take approximately \qty{20}{\minute}.
However, all mutants are identified in all circuits.
Regarding the assertion locations, the relevant one for identifying a mutation depends on the circuit type.
For \gls{qft} circuits, the final assertions detect $95.14\%$ of mutants, compared with only $2.55\%$ for static and $1.23\%$ for dynamic \gls{iqft}, aggregated over all fault types.
This is due to the order of the gates:
in \gls{qft} circuits, the $CP(\theta)$ gates are the last ones before the final assertions.
Therefore, all cases that mutate these gates cannot be identified any earlier.
In \gls{iqft} circuits, the $U(\theta)$ gates are the first to be executed, while only mutants involving the $\operatorname{reset}$ gates are caught by the final assertions.
This shows that both intermediate and final assertions are relevant in different scenarios.

Finally, we observed that our framework can also identify multiple errors during the same run with the assertion failure handling described in \cref{sec:main:assert}.
While each mutant introduces exactly one fault, the cases where a measurement is removed result in a faulty classical state $\widetilde{\sigma}$ that is repeatedly referenced in classically conditioned $P$ gates.
For example, in \cref{fig:qft:iqftd}, if the first measurement is removed, this affects the result of the first and second $P$ gate, and therefore the assertions with $\Phi=x_1/2$ and $\Phi=x_2/2$.
Therefore, the same mutant triggers assertion failures on multiple paths through the circuit.
If, instead of asserting the quantum state $\widetilde{Q}$, we assert the measurement result in $\widetilde{\sigma}$ directly, the root cause is identified and the execution is stopped immediately, resulting in only one assertion failure.

\subsection{Baseline Comparison}
As discussed in \cref{sec:rw}, other works have also explored the symbolic execution of quantum circuits in different directions.
\symqv{}~\cite{symqv} supports general static circuits, and assertions that define desired properties similar to our framework.
As part of their evaluation, they examined \gls{qft} circuits, with one assertion that checks the entire final state.
\Cref{fig:eval:comp} illustrates how the run time of \symqv{}\cite{symqv} and our framework compare for \gls{qft} circuits with a rising number of qubits.
As can be seen, \symqv{} is drastically slower, and reaches run times of over \qty{12}{\hour} for 12 qubits, while our framework finishes in less than \qty{2}{\second}.
The reason for this is that \symqv{} targets a general execution, and therefore often has to construct the complete $2^n$ symbolic state vector for $n$ qubits, and execute matrix-vector multiplications for state transitions.
However, these run times limit scalability to larger circuits under the considered QFT benchmark.
In comparison, our abstraction allows for a separate representation of each qubit, and both state transitions and assertion checks are executed separately.
While our abstraction only supports a restricted symbolic domain, it does allow for an efficient and scalable verification of a highly relevant subset of quantum algorithms.

\section{Conclusion}
We propose a framework for the symbolic execution of static and dynamic circuits.
By defining an abstracted symbolic representation of the quantum state that focuses on the phase domain, we avoid constructing the entire state space, and enable fast state transitions and property checking.
Our evaluation shows that our approach is appropriate for identifying over 2000 mutants across multiple common fault types, and further succeeds in a fast complete verification of static \gls{qft} circuits with up to 80 qubits ($<$\qty{5}{\hour}), and static and dynamic \gls{iqft} circuits with up to 120 qubits ($<$\qty{2}{\minute}).
In contrast to the more general symbolic execution approach that often constructs the entire symbolic state vector of a circuit and consequently computes state transitions with matrix-vector multiplications, our framework proved drastically more efficient.
This shows that, even if targeting only a restricted symbolic domain limits the number of applicable circuits,
it is an appropriate step towards the practical verification of quantum circuits of realistic size.
Future work could investigate how this approach translates to a wider range of quantum algorithms.

\section*{Acknowledgments}
This work was partly funded by the German Federal Ministry of Research, Technology and Space (BMFTR) through the EASEPROFIT (grant no. 16KIS2127), EQeS (grant no. 13N17378), and ExaVerse (grant no. 01IW25003) projects, and by the German Research Foundation (DFG) through the CONAD-QC project (grant no. 559888852). This research was conducted within the scope of the DFG Priority Programme 2514: Quantum Software, Algorithms and Systems.

\bibliographystyle{IEEEtran}
\scriptsize
\bibliography{debug}

\end{document}